# I2DM: A Monte Carlo framework for ion irradiation on two-dimensional materials

Tianzhao Li[a,b], Wenjin Gao[a,b], Guoxiang Zhi[c], Shuwei Zhai[a,b], Jiahua Xu[b,d], Ling Zhang[a,b], Weijuan Hu[a,b], Biyu Song[a,b], Shuoke Xu[a,b], Miao Zhou[a,b,c,*]

*[a]School of Physics, Beihang University, Beijing 100191, China*
*[b]Hangzhou International Innovation Institute, Beihang University, Hangzhou 311115, China*
*[c]Tianmushan Laboratory, Hangzhou 310023, China*
*[d]College of Science, China Jiliang University, Hangzhou, 310018, China*

## Abstract

Recent years have witnessed a surge of research on the structure, property and performance engineering of two-dimensional (2D) materials by ion irradiation. Compared to the 3D counterparts, 2D systems exhibit drastically different and even counter-intuitive irradiation response, and an atomic insight into the ion bombardment and defect formation is essential. In this work, we develop a theoretical framework I2DM for simulating ion irradiation on two-dimensional (2D) materials using Monte Carlo (MC) algorithm. I2DM can generate incident ions with adjustable ion species, incident energy, ion fluence and incident angle. Based on binary collision approximation (BCA), the primary collisions, cascade collisions and defect recombination during irradiation process are explicitly described. As output, details on the defect type/yield and morphology of irradiated material are provided. We have performed systematic simulations on three typical 2D structures, including graphene, *h*-BN, and $MoS_2$ under different ion irradiation conditions, and reveal that the obtained results are in excellent agreement with the available experimental measurements and molecular dynamics data. The developed framework is generally applicable and computationally efficient, highly valuable for understanding the fundamental mechanism of ion irradiation on 2D systems and designing/optimizing low-dimensional structures for nanoelectronics, spintronics, optics, energy storage and environmental protection.

## Program summary

Program Title: I2DM

CPC Library link to program files:

Licensing provisions: GPLv2

Programming language: Python

Supplementary material: Supplementary material is available.

Nature of problem: A general MC framework for simulating ion irradiation on 2D materials; calculate the energy loss by nuclear stopping and electronic stopping; simulate primary/cascade collisions and defect recombination; predict defect type/yield and morphology of 2D target.

Solution method: This framework uses BCA to describe nuclear stopping for the irradiation process; the energy loss by electronic stopping is computed by a semiempirical model combining Oen-Robinson model and Lindhard-Scharff model; simultaneous collision is included for describing many-body interaction; capture radius is introduced to simulate defect recombination.

[*]Corresponding author.
E-mail address: mzhou@buaa.edu.cn

# 1. Introduction

Two-dimensional (2D) materials have attracted enormous attention in scientific and engineering communities since the first mechanical exfoliation of monolayer graphene in 2004 [1,2]. Up to now, tremendous efforts have been made in developing other 2D structures beyond graphene, including but not limited to *h*-BN [3,4], transition metal dichalcogenides (TMDs) [5,6], MXenes [7,8], black phosphorene [9,10] and 2D metal-organic frameworks [11,12]. Due to the unique structural, mechanical, thermal, electronic and optical properties, these materials hold significant potential for a wide range of applications, such as transistors [13], supercapacitors [14], photodetectors [15], sensors [16], energy storage [17] and biomedical applications [18,19].

In 2D materials, structural defects, such as vacancies, interstitials, substitutional impurities, adatoms, edges and grain boundaries [20], are unavoidable during synthesis or device fabrication process [21]. Due to the high surface-to-volume ratio, the physicochemical properties of 2D systems are greatly affected by the presence of defects [22]. On the one hand, many defects can lead to the deterioration of properties [23]. For instance, earlier studies showed that the practical performance of graphene-based devices is far below its intrinsic behavior due to inherent defects [24,25]. On the other hand, defects in 2D materials could also act as carrier donors [26], color centers [27], single-phonon emitters [28], catalytic sites [29] and anchoring points for supported nanocatalysts [30], beneficial for new functionality. As an example, sulfur vacancies in $MoS_2$ introduce electron donor states in the band gap, which induce n-type doping and enhances the transport properties [26,31]. In this sense, it is crucial to understand the nature of these defects and control their formation in 2D structures to realize high-performance devices for real applications [32].

Among various approaches, ion beam irradiation has been most widely employed for defect generation and property engineering in materials [33]. The ion beam irradiation technique was originally applied in 3D bulk systems, such as ion implantation in semiconductors [34,35]. Recently, significant progress has been made in the structural modulation and performance control of 2D systems using ion irradiation [36–38]. For instance, Sarkar et al. introduced boron vacancies in *h*-BN using low-energy $He^+$ ion beam, leading to a robust photoluminescence emission at 1.55 eV from 10 K to room temperature [39]. Willke et al. utilized low-energy ion implantation to tailor the magnetotransport property of graphene [40], and found that the magnetoresistance of boron ion irradiated graphene decreases with the increase of magnetic field, in sharp contrast with the case of pristine graphene with a positive correlation between magnetoresistance and external field [40]. Interestingly, Long et al. observed antiferromagnetic to ferromagnetic transition in 2D CrSBr crystals when exposed to high-energy He ions [41]. Furthermore, ion irradiation also provides a powerful tool to explore the damage effects of structural materials for extremely harsh environments [42], e.g., nuclear reactors or space devices.

Despite these advances, limitations still exist in the realm of ion irradiation on 2D systems. Firstly, most experiments lack good controllability and repeatability, and sometimes they rely on high-price equipment (such as swift heavy ion irradiation). Second, the prevailing research of ion irradiation on 2D materials has focused on graphene and TMDs, but less is known about the irradiation response of other systems [43]. Most importantly, 2D materials exhibit drastically different and even counter-intuitive irradiation response compared to the 3D counterparts. Especially, for 3D materials, more damage will be created with higher ion energies, but for 2D systems, ions with higher energies will go through the layer without producing much damage through ballistic collisions. Therefore, to fully leverage the opportunity of ion irradiation engineering of 2D materials, it is imperative to understand the fundamental mechanisms of defect formation and optimize the irradiation conditions, such as incident ion species, kinetic energy, ion fluence and incident angle, for practical implementation. To this end, theoretical simulations at an atomic scale are valuable tools for obtaining microscopic insights into materials under irradiation [44].

In literature, plenty of theoretical methods have been developed for exploring the irradiation response of 3D materials. However, for 2D systems, there are still challenges. On the one hand, simulation techniques such as non-adiabatic Ehrenfest dynamics, *ab initio* molecular dynamics (AIMD), and analytical potential molecular dynamics (APMD), are difficult to meet the requirements of irradiation on 2D targets with large target size ($> 10^5$ atoms), high fluence ($> 10^{15}$ ion/$cm^2$) and high incident energy (> 1 MeV) owing to the high-demanding computational efforts [36]. On the other hand, current available Monte Carlo (MC) approaches are not applicable to the ion irradiation on 2D targets. Specifically, MC based codes such as SRIM [45], IM3D [46], TRIDYN [47], ACAT [48], F-TRIDYN [49], and RustBCA [50] treat the target as an amorphous matrix with a homogenous density, which fail in low-dimensional structures because the detailed account of scattering processes at the atomic level is necessary for correct description of the response of nanoscaled materials to ion irradiation. Other MC codes, including

MARLOWE [51], ACOCT [52], IMSIL [53], OKSANA [54], and SARIC [55], mainly focus on 3D crystals with simple cubic, body centered cubic (BCC), and face centered cubic (FCC) structures, which cannot be applied to 2D systems. Therefore, it is of paramount importance to develop an accurate, efficient and cost-effective approach to describe the ion irradiation process and simulate the irradiation response of 2D materials in the context of both fundamental research and practical application.

In this work, we introduce a general MC framework, named as I2DM, for simulating the ion irradiation on 2D materials. I2DM first generates incident ions with tunable ion species, incident energy, ion fluence and incident angle. Then, the primary collisions, cascade collisions and defect recombination processes are treated based on binary collision approximation (BCA). At last, the statistical data of defects, including defect type/yield and the morphology of irradiated target are provided in detail. For verification, we choose graphene, *h*-BN, and $MoS_2$ as three prototype probes, and systematically investigate the irradiation response. It is found that the simulated results with different irradiation conditions are highly consistent with the previously reported experimental results and MD data. Compared to the available MC codes such as SRIM [45] and MARLOWE [51], I2DM explicitly describes the atomic structure of material and is readily applied to different 2D systems. Meanwhile, it can simulate large-size systems ($> 10^5$ atoms), consuming much less computing cost with faster speed compared to the MD method. With high accuracy, fidelity and low-cost, we expect the developed framework to pave an avenue for future exploration of unprecedented ion irradiation effects in low-dimensional structures and design/optimization of new materials for diverse disciplines.

## 2. Algorithm

### *2.1 Treatment of binary collision*

The quasi-elastic collision can be described with sufficient accuracy by classical mechanics. Here, we refer to projectile atom as “ion” throughout the text. Fig. 1 shows the trajectories of a projectile ion and a target atom that interact according to a conservative central repulsive force. Initially, the projectile ion (nuclear charge $Z_p$, mass $m_p$, initial kinetic energy $E_0$) is located at the point $P_0$, and the target atom (nuclear charge $Z_t$, mass $m_t$) sits at $T_0$. The two particles are separated by a large distance such that their interaction can be neglected. As they move, the two particles reach the apsis of collision, where the distance between two particles is minimum, as depicted by their positions in Fig. 1. The two particles continue moving until they are separated by a distance beyond which the interaction between the two particles can be ignored again. In this context, several terms of interest can be defined, including the impact parameter $p$, the barycentric scattering angle $\theta$, the scattering angle $\varphi$ of projectile ion, and the scattering angle $\psi$ of target atom.

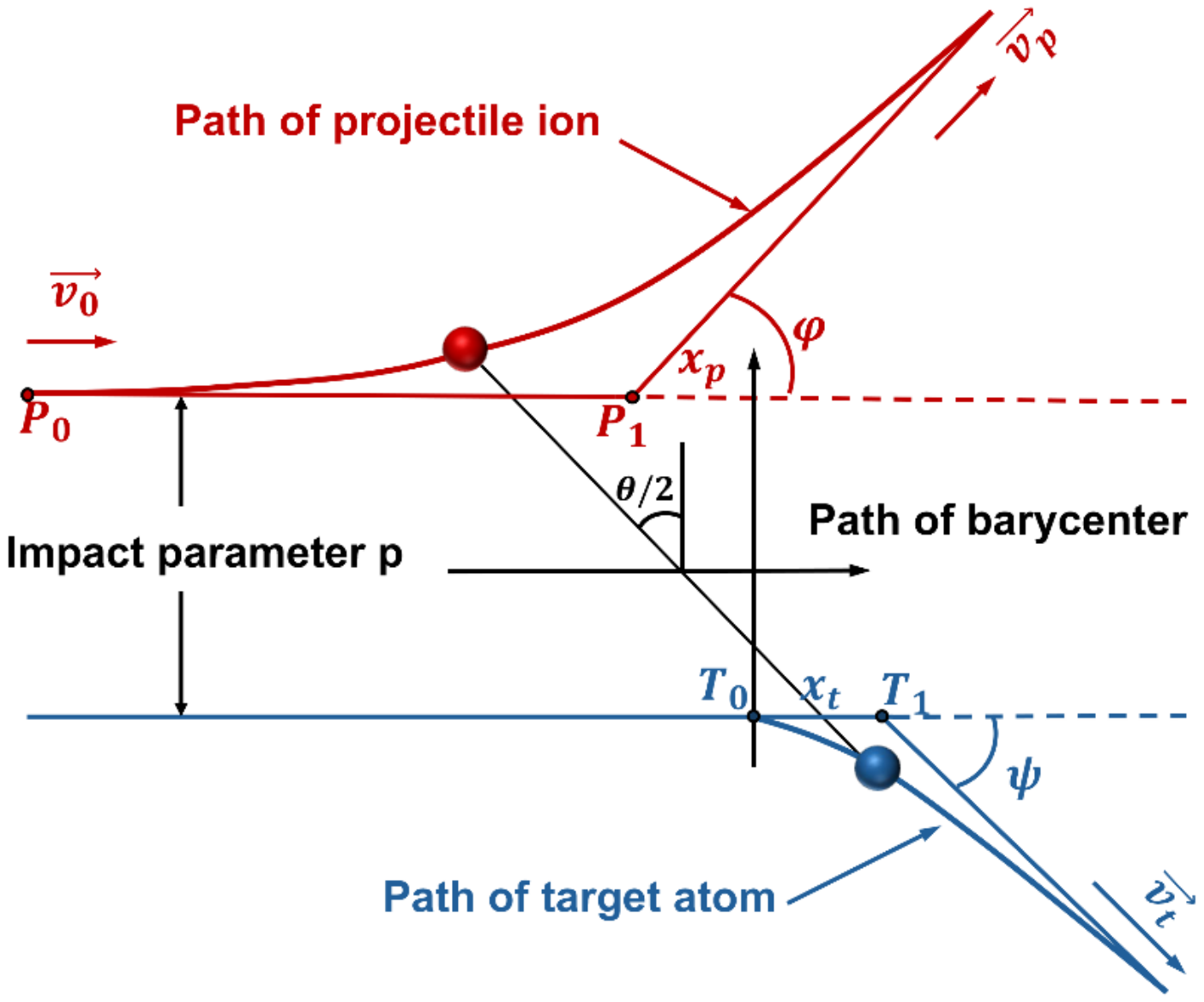

**Fig. 1** Classical binary collision model with trajectories of the projectile ion and the target atom that interact according to a central repulsive potential. The positions of two particles are shown at the apsis of collision. Red ball represents the projectile ion and blue ball denotes the target atom.

Detailed analyses of the equations of motion that describe the trajectories yield the barycentric scattering angle $\theta$ as,

$$\theta = \pi - 2p \int_R^\infty [r^2 g(r)]^{-1} \mathrm{d}r, \tag{1}$$

and the time integral $\tau$ as,

$$\tau = (R^2 - p^2)^{1/2} - \int_R^\infty [g(r)^{-1} - (1 - p^2/r^2)^{-1/2}] \mathrm{d}r, \tag{2}$$

where,

$$g(r) = [1 - p^2/r^2 - V(r)/E_r]^{1/2}. \tag{3}$$

In Eqs. (1-3), $R$ is the minimum distance between the projectile ion and the target atom, which is defined by $g(R) = 0$. $E_r$ is the relative kinetic energy in the center of mass system defined by $E_r = m_t E_0/(m_p + m_t)$. $V(r)$ is the central potential of interaction between the two particles. In this work, we use the Ziegler-Biersack-Littmark universal interatomic potential [56],

$$V(r) = \frac{Z_p Z_t e^2}{r} \Phi(\frac{r}{a_U}), \tag{4}$$

where $e$ is the elementary charge. The quantity $a_U$ is the “universal” screening length [56],

$$a_U = \frac{0.8854}{Z_p^{0.23} + Z_t^{0.23}} a_0, \tag{5}$$

where $a_0$ is the Bohr radius. $\Phi(x)$ is the screening function, which can be expressed as a sum of exponential terms [56],

$$\Phi(x) = \sum_{i=1}^{4} A_i \exp(-B_i x), \tag{6}$$

with

$$A_1 = 0.1818, A_2 = 0.5099, A_3 = 0.2802, A_4 = 0.02817,$$

$$B_1 = 3.2, B_2 = 0.9423, B_3 = 0.4028, B_4 = 0.2016.$$

The scattering angle $\varphi$ of projectile ion and the scattering angle $\psi$ of target atom can be respectively expressed as,

$$\tan\varphi = m_t \sin\theta/(m_p + m_t \cos\theta) \ , \tag{7}$$

$$\tan\psi = \sin\theta/(1 - \cos\theta). \tag{8}$$

In the quasi-elastic collision, it is assumed that $E_r$ is conserved, and an energy $Q$ is lost by electron excitation. The energy transferred to the target atom in the collision is,

$$E_t = \frac{4 m_p m_t}{(m_p + m_t)^2} E_0 \sin^2(\theta/2). \tag{9}$$

Therefore, the energy of the projectile ion after scattering is,

$$E_p = E_0 - E_t - Q. \tag{10}$$

In I2DM, particles are assumed to move along straight-line segments, which are the asymptotes of their paths in the laboratory system. As shown in Fig. 1, during the collision, the projectile ion moves from $P_0$ to $P_1$, while the target atom is displaced from $T_0$ to $T_1$. The abscissas of deflection points $P_1$ and $T_1$ are given by [51],

$$x_p = [2m_p\tau + (m_t - m_p)p\tan(\theta/2)]/(m_t + m_p) \ , \tag{11}$$

$$x_t = p\tan(\theta/2) - x_p. \tag{12}$$

Obviously, BCA focuses on two key quantities, the barycentric scattering angle $\theta$ and the time integral $\tau$. In addition, it only considers the motions of projectile and displaced targets, ignoring the motions of other lattice atoms that are not displaced. Therefore, the irradiation process can be reduced to a series of binary collisions, which include primary collisions between projectile ions and target atoms, as well as cascade collisions between target atoms. In this regard, the BCA approach is much faster than MD, as MD requires solving the equations of motion for all atoms in the simulation system.

## *2.2 Inelastic electronic energy loss*

As a crucial part of the energy loss mechanism, electronic stopping has been extensively studied for ion implantation simulations. Several electronic stopping power models have been proposed, which can be roughly classified into local models and nonlocal models [57]. In the local models, such as the Firsov model [58] and the Oen-Robinson model [59], electronic stopping is generally considered to be the result of electron exchange between projectile ions and target atoms. In contrast, the nonlocal models consider electronic stopping as a dragging force, which does not affect the direction of projectile ions, as represented by the Lindhard-Scharff model [60].

Here, to compute the energy loss by electronic stopping, an improved semi-empirical model [57] that combines local part and nonlocal part is employed in this framework. Slight modifications have also been made to make this model suitable for 2D materials. In particular, for each collision the energy loss due to the electronic stopping is,

$$Q = Q^{loc} + Q^{nl}, \tag{13}$$

$$Q^{loc} = \frac{x^{loc}S_e}{2\pi a^2}\exp(-p/a), \tag{14}$$

$$Q^{nl} = NS_e[x^{nl} + x^{loc}(1 + p_{max}/a)\exp(-p_{max}/a)], \tag{15}$$

where $N$ represents the atomic surface density of a certain layer in 2D target. $p_{max}$ is the maximum impact parameter, which is chosen as half of the lattice constant. $a$ is defined as, $a = 1.45a_U/(0.3Z_p^{0.4})$. $x^{nl}$ is assumed to be a function of energy $E_r$, which takes the form,

$$x^{nl} = \beta(\frac{E_r a_U}{Z_p Z_t e^2})^{0.075}, \tag{16}$$

with $x^{nl} + x^{loc} = 1$, $0 \leq x^{nl} \leq 1$ and $0 \leq x^{loc} \leq 1$. $S_e$ is the electronic stopping power in an amorphous target following [57],

$$S_e = \frac{\alpha k_{LS}\sqrt{E_m}}{\{[\frac{A}{\ln(A+A^{-1}+\exp(1)-2)}]^{\delta/2}+A^{-\delta/2}\}^{1/\delta}}, \tag{17}$$

with $\delta = 1.425$ and $A = E_0/E_m$. Here, $E_m = \frac{1}{2}m_p Z_i^{4/3} v_b^2$, with $v_b$ the Bohr velocity. $k_{LS}$ is from the Lindhard-Scharff model [60], which takes the form,

$$k_{LS} = \frac{1.212Z_p^{7/6}Z_t}{(Z_p^{2/3}+Z_t^{2/3})^{3/2}m_p^{1/2}}. \tag{18}$$

Equations (13-18) suggest that for each ion species, two free parameters ($\alpha$ and $\beta$) are needed to compute the electronic stopping power. The $\alpha$ and $\beta$ values of different ion species are presented in Table S1 in the Supplementary Material.

## *2.3 Treatment of displacement model*

We employ a displacement model that has been used in MARLOWE [51]. Three parameters, including $E_d$, $E_b$, and $E_c$, are used in cascade development, where $E_d$ represents the threshold energy for producing displacements, $E_b$ is the binding energy that needs to overcome for the target, and $E_c$ is a preassigned value. According to Eqs. (9) and (10), after primary collision, a kinetic energy $E_t$ is transferred to the target atom and the projectile ion has a residual kinetic energy $E_p$. When $E_t$ is smaller than $E_d$, the target atom oscillates around its original position and eventually stops [61]. When $E_t$ exceeds $E_d$, the target atom is displaced and added to the cascade list with kinetic energy $E_t' = E_t - E_b$. The history of projectile ion is terminated when $E_p$ drops below $E_c$. In this work, we set $E_b = E_d$ and $E_c$ = 5 eV [57].

## *2.4 Improvement of BCA*

One major limitation of BCA lies in the fact that it fails to correctly describe the defect evolution during the last stages of cascade collision when the projectile slows down below a certain energy threshold. When the kinetic energy of projectile is relatively low, binary collisions can no longer be considered as isolated events. As suggested by Robinson and Torrens [51], many-body effects might start to occur for the projectiles with velocity below that of longitudinal waves of sound in the solid. In addition, BCA cannot account for complex processes that take place during the cascade, such as the recombination and agglomeration of displaced atoms and vacancies, as revealed by MD calculations [62,63]. Therefore, it is necessary to make some corrections to improve the BCA method. In I2DM, we introduce two corrections, i.e., simultaneous collision and defect recombination.

### *2.4.1 Simultaneous collision*

When the projectile has a non-negligible kinetic energy and passes near the center of two or more atoms, many-body interaction should be considered. Unfortunately, a rigorous calculation is impossible for the many-body effect. In this work, we improve the previously proposed simultaneous collision model [52] according to the law of conservation of momentum, focusing on the velocity direction of projectile after simultaneous collision.

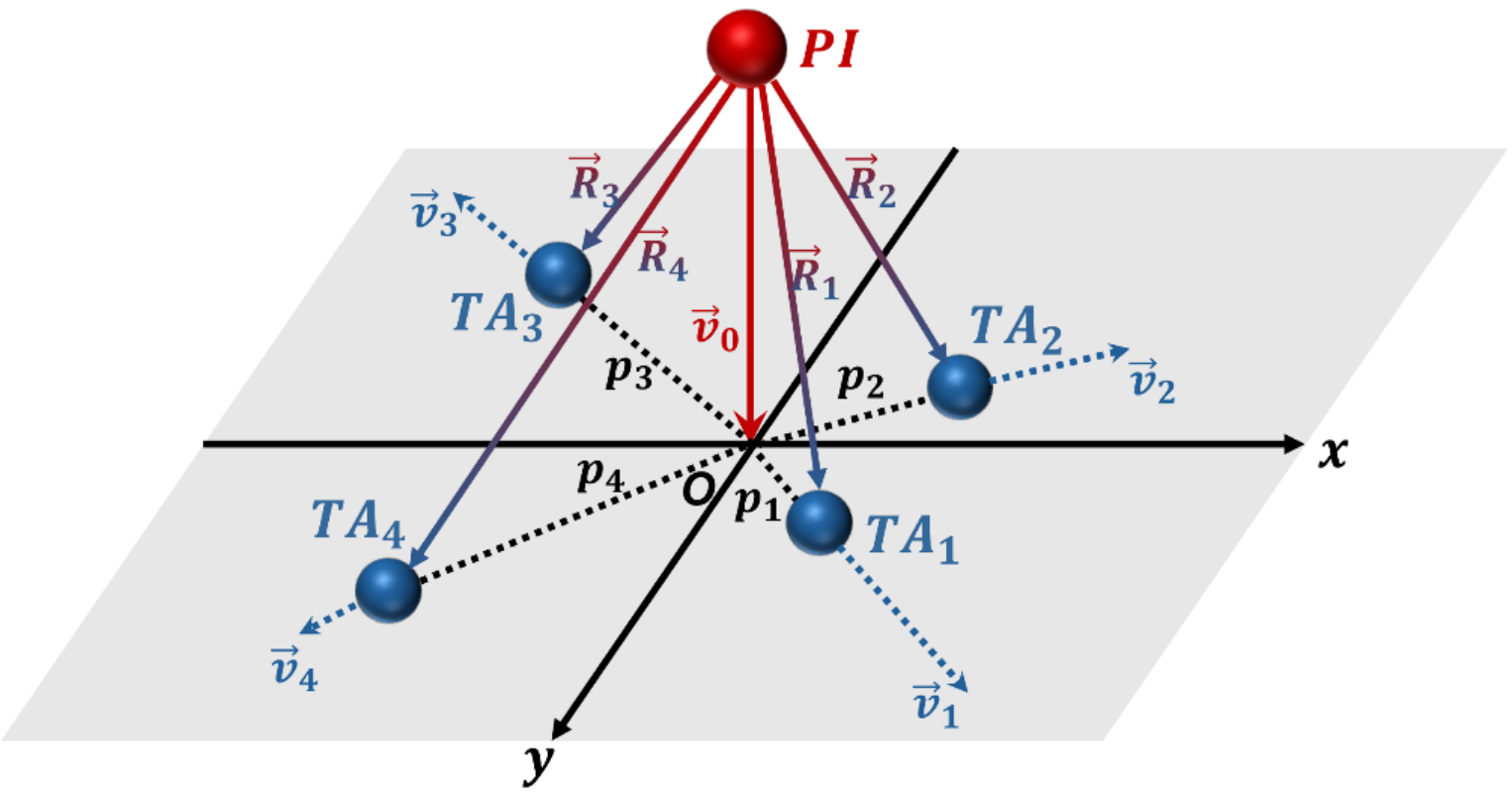

**Fig. 2** The improved simultaneous collision model used in I2DM.

**Figure 2** illustrates the improved simultaneous collision model consisting of a projectile ion ($PI$) and several target atoms ($TA$). Several parameters are defined, including the initial velocity of $PI$ ($\vec{v}_0$), the impact parameter between $PI$ and $i$th target atom $TA_i$ ($p_i$), the position of $TA_i$ relative to $PI$ ($\vec{R}_i$), and the velocity of $TA_i$ scattered by binary collisions with $PI$ ($\vec{v}_i$). The criteria of simultaneous collision follow [52],

$$|p_i - p_j| < p_{max} \quad (i \neq j, \text{ with } i, j < N_t) \tag{19}$$

$$|(\vec{R}_i - \vec{R}_j) \cdot \hat{e}_0| < q_{max} \quad (i \neq j, \text{ with } i, j < N_t) \tag{20}$$

where $\hat{e}_0$ is the direction of $\vec{v}_0$, $p_{max}$ is the maximum impact parameter as defined in Eq. (15), and $q_{max}$ is set to the sum of the atomic radius of $TA_i$ and $TA_j$.

In I2DM, the velocity of $PI$ after simultaneous collision is derived from the law of conservation of momentum, and can be expressed as,

$$\vec{v}_{PI} = \vec{v}_0 - \frac{\sum_{i=1}^{N_t} m_{t,i}\vec{v}_i}{m_p}, \tag{21}$$

where $m_{t,i}$ is the mass of $TA_i$, and $N_t$ is the number of target atoms in simultaneous collision. The energy $E'_{t,i}$ transferred to $AT_i$ and electronic energy loss $Q'_{t,i}$ in simultaneous collision are given as,

$$E'_{t,i} = \eta E_{t,i}, \tag{22}$$

$$Q'_{t,i} = \eta Q_{t,i}, \tag{23}$$

where $E_{t,i}$ and $Q_{t,i}$ are the transferred energy and electronic energy loss in the independent binary collision between $PI$ and $TA_i$, respectively. $\eta$ is defined as [52],

$$\eta = \frac{N_t E_0}{N_t E_0 + (N_t - 1)\sum_{i=1}^{N_t} E_{t,i}}. \tag{24}$$

Based on the conservation law of energy, the energy of projectile after simultaneous collision is derived from Eq. (10), which is expressed by,

$$E'_p = E_0 - \sum_{i=0}^{N_t} (E'_{t,i} + Q'_{t,i}). \tag{25}$$

The abscissas of deflection points of $PI$ and $TA_i$ are calculated as,

$$x'_p = \eta \sum_{i=1}^{N_t} x_{p,i}, \tag{26}$$

$$x'_{t,i} = \eta x_{t,i}, \tag{27}$$

where $x_{p,i}$, and $x_{t,i}$ are the abscissas of deflection points of $PI$ and $TA_i$ obtained from Eqs. (11, 12).

#### *2.4.2 Recombination of defect*

During cascade, lattice atoms are displaced from their original positions, leaving behind vacancies and interstitials, i.e., Frenkel defects. The recombination of Frenkel defects is expected to play a major role in governing the irradiation resistance of materials [63]. Here, we introduce capture radius to simulate the recombination process during cascade. If a self-interstitial atom is located inside the capture radius of a vacancy, it recombines with the vacancy and results in annihilation of the Frenkel defect. In this work, the capture radius is set as the lattice constant of target material by default.

### *2.5 Details of I2DM*

#### *2.5.1 Irradiation simulator*

As illustrated in Fig. 3, the irradiation simulator is composed of a fixed 2D target material and an adjustable ion source. Parameters of the ion source, e.g., shape, size, ion species, initial kinetic energy, ion fluence, and incident angles, can be tuned flexibly to simulate different irradiation conditions. The range of in-plane angle $\phi$ can be set from $0^{\circ}$ to $360^{\circ}$, and the out-of-plane angle $\gamma$ from $0^{\circ}$ to $88^{\circ}$.

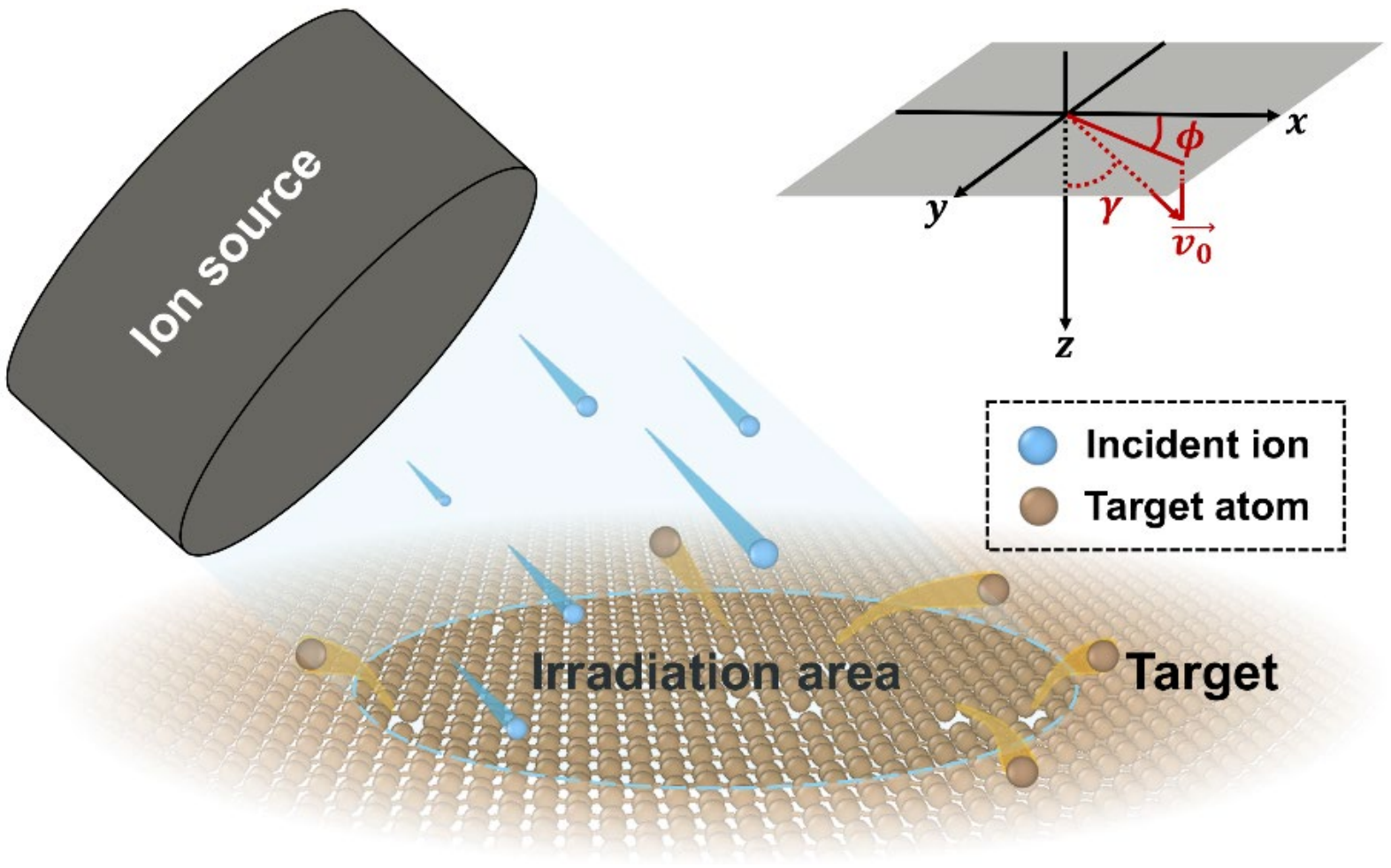

**Fig. 3** Schematic of the irradiation simulator. The target is exemplified by structure of graphene. Inset shows the coordinates used to define the incident direction.

### *2.5.2 Simulation process*

The flowchart of I2DM is shown in Fig. 4. The simulation starts with the initialization of irradiation simulator based on the input parameters of ion source and target material. Then, an ion is emitted from the ion source, and the irradiation process begins. The incident ion collides with its collision partners, and the primary knocked-on atoms (PKAs) cause cascade collisions until their kinetic energies drop below $E_c$ or the PKAs are escaped from the target material. After all collisions are terminated, defect recombination is performed based on the capture radius. An ion event, including ion generation, primary/cascade collision, and defect recombination, is performed iteratively until the irradiation fluence $f$ exceeds the prespecified value $f_0$. Finally, details of the defect type, yield and morphology of the target, are provided as output, which could be used for further analyses.

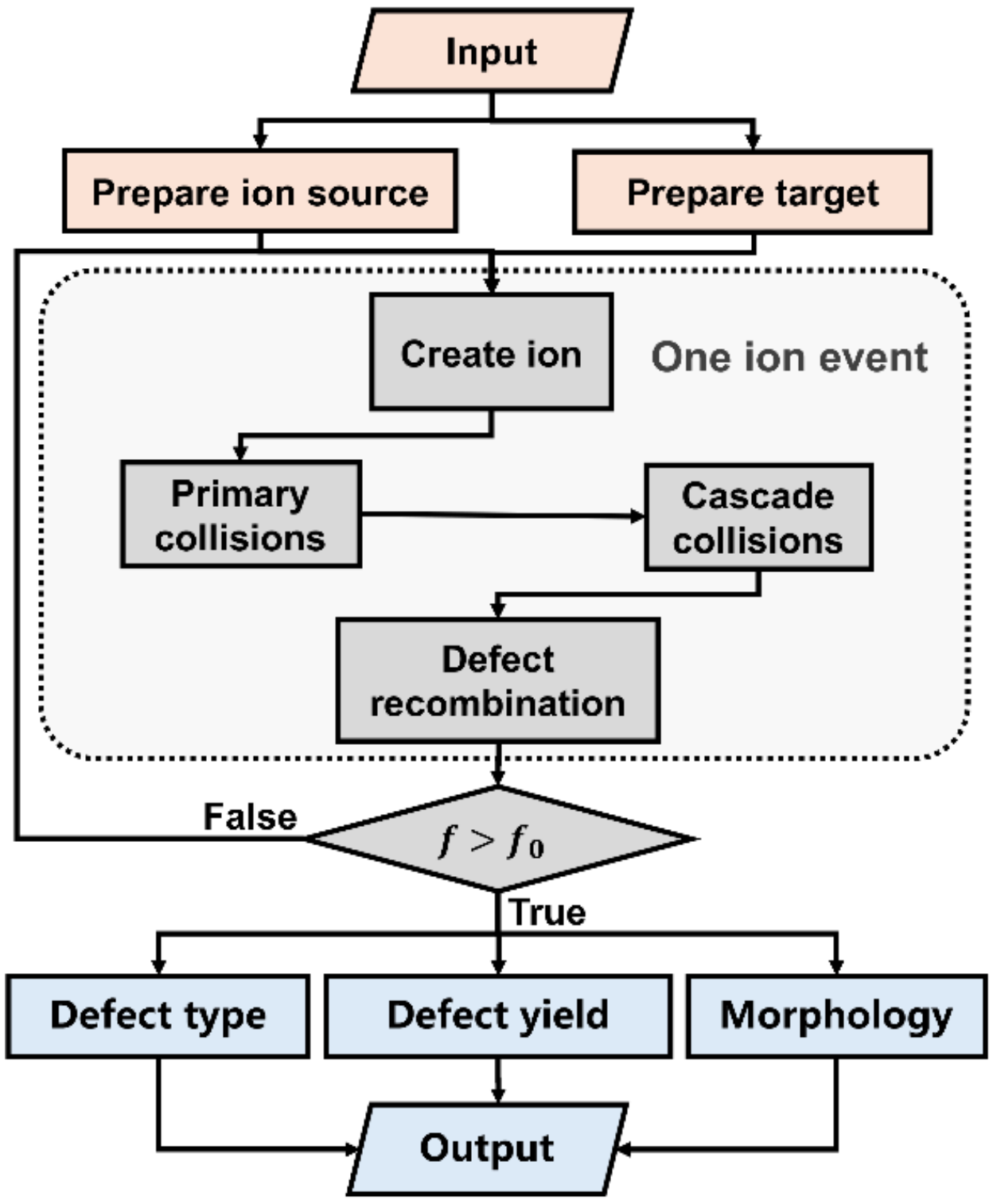

**Fig. 4** Simulation flowchart of the I2DM code.

### *2.5.3 Computational efficiency*

As the BCA approach only accounts for the motions of projectile ions and target atoms, it is much faster than MD simulations. To show this, we have simulated the ion irradiation of a $100 \times 100$ supercell of graphene (20000 C atoms) bombarded by 100 incident Ar ions with an incident energy of 1 keV by I2DM and LAMMPS [64]. With the used hardware (Intel Xeon Silver 4214R CPU), I2DM completes the simulation within 30 seconds with a single CPU core, while LAMMPS consumes more than 3 hours with 64 cores. Therefore, the developed framework I2DM can be $>10^4$ times faster than LAMMPS package, demonstrating the high computational efficiency for large-scale simulations.

## 3. Examples and verification

To verify the validity of the developed framework, we have systematically investigated the ion irradiation effects on various 2D materials and compared the results with available data reported in previous experiments and MD simulations. Here, graphene, *h*-BN and $MoS_2$, are used as prototype probes, as they represent typical 2D structures with semi-metallic, insulating and semiconducting behaviors, and have been most widely studied from both experimental and theoretical sides in literature.

The input parameters comprise structural information and displacement threshold energy of the target. Specifically, I2DM determines the Bravais lattice type and atomic positions from the input structure, such as the *POSCAR* or *CONTCAR* file in *Vienna Ab initio Simulation Package* (VASP) [65,66]. The displacement threshold energy, defined as the minimum initial kinetic energy to sputter an atom from the target material [67], can be obtained from experimental measurements or MD simulations. In this work, we calculate displacement threshold energy via AIMD, in which an initial velocity is assigned to the recoil atom, and then an AIMD simulation is performed to simulate the time evolution of the system. The initial kinetic energy of the recoil atom is increased until it is high enough for the atom to escape from its lattice site without immediate recombination with the resulting vacancy. Our calculated displacement threshold energies of graphene, *h*-BN and $MoS_2$ are listed in Table S2, which are in accordance with the values obtained in literatures [67–70]. In the following, we will discuss the simulated results for the three structures in detail.

### *3.1 Graphene*

As the first isolated 2D system, graphene has been most extensively studied by ion beam irradiation. In experiment, incident ions such as He, C and H with varied kinetic energies have been used to explore the irradiation response of graphene [71–74]. As a benchmark, here we first performed irradiation simulations focusing on the defect yield and compared the results with experimental measurements. As shown in Table 1, the defect yields obtained by I2DM are generally in perfect agreement with the experimentally measured data. For instance, when graphene is bombarded with He ion with an incident energy of 3.0 MeV, the defect yield was calculated to be $2.272 \times 10^{-4}$/ion, which is highly consistent with the experimental value of $2.3 \times 10^{-4}$/ion [71]. The defect yield generated by C ion with an incident energy of 500.0 keV is 0.0276/ion, which also agrees well with the experimental data (0.032/ion) [72]. Therefore, the developed framework can predict the defect generation with high reliability.

**Table 1** Results on the defect yield obtained by I2DM simulations and experimental measurements.

| Ion | Energy | I2DM yield (/ion) | Exp. yield (/ion) |
| --- | --- | --- | --- |
| He | 3.0 MeV | $2.272 \times 10^{-4}$ | $2.3 \times 10^{-4}$ [71] |
| C | 500.0 keV | 0.0276 | 0.032 [72] |
| H | 2.0 MeV | $1.8 \times 10^{-5}$ | $1.43 \times 10^{-5}$ [73] |
| He | 3.04 MeV | $2.286 \times 10^{-4}$ | $2.6 \times 10^{-4}$ [74] |

In order to systematically explore ion irradiation effects on graphene, we have performed simulations using different noble gas ions, including He, Ne, Ar, Kr, and Xe, with a wide range of incident energies (20 eV ~ 10 MeV). Fig. 5(a) presents the simulated average number of sputtered target atoms as a function of incident energy. Clearly, in the low energy regime, the average number of sputtered atoms increases rapidly with incident energy before reaching a peak. The maximum number of sputtered target atoms is highly dependent on the incident ion species, with heavier ions yielding larger peak values. As the incident energy further increases, the average number decreases due to the drop of cross section for defect generation. These observations are in alignment with previous APMD simulations [see Fig. 5(b)] [68]. Detailed analyses of the generated defects reveal that the prevailing defects (>90%) are single and double vacancies. The calculated probabilities for the formation of single vacancies and double vacancies as a function of ion energy are shown in Fig. 5(c) and 5(e), respectively. When irradiated by He, Ne and Ar ions, the formation probabilities of both single vacancies and double vacancies first increase with incident energy, and then gradually decrease due to the reduced cross section. Interestingly, for heavy ions like Xe and Kr, the formation probability of single vacancies exhibits two peaks in the energy range of 200 eV~ 10 keV, with a valley between two peaks located exactly at the peak position of probability for forming double vacancies. This behavior can be interpreted as follows. In the low energy regime (<~200 eV), collision kinetics drives the target atoms mostly out of the graphene plane, leaving the target system without further damage, as evidenced by the abundance of single vacancies. As the incident energy increases, the recoil angle of PKA becomes closer to the graphene plane, which is conducive for cascade collision and double vacancy formation. However, the increase of incident energy also leads to the decrease of energy transferred to PKA, which hinders the displacement of adjacent target atom and the formation of double vacancies. As a result, the competition between energy transfer and recoil angle of PKA results in the observed formation probabilities of single and double vacancies. Remarkably, the calculated formation probabilities of single vacancies and double vacancies match well with those obtained by APMD [see Fig. 5(d) and 5(f)] [68], demonstrating the high accuracy of the developed framework.

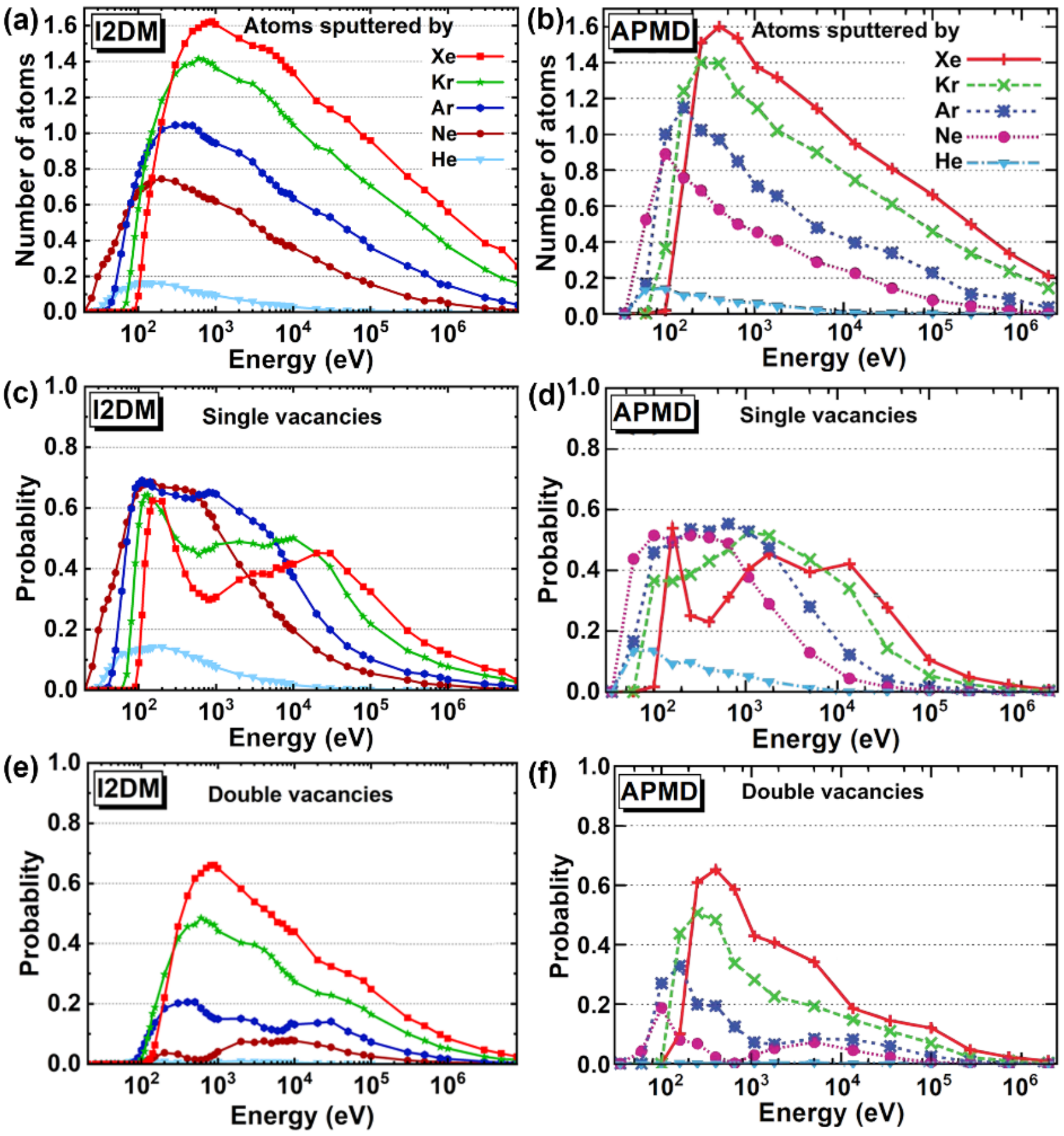

**Fig. 5** Production of defects in graphene under the irradiation of He, Ne, Ar, Kr and Xe ions obtained by I2DM and APMD. The APMD results are from literature [68]. (a,b) Average number of sputtered atoms as function of ion energy. (c,d) Formation probability of single vacancies as a function of ion energy. (e,f) Formation probability of double vacancies as a function of ion energy. Modified with permission [68]. Copyright 2010, APS publications.

### *3.2 h-BN*

As an insulator with a large band gap, *h*-BN has received widespread attention from both academic and industrial communities, and the defects in *h*-BN have intensively explored in recent years for single photon emission with significant potential in quantum information processing and optoelectronics [28]. In particular, ion irradiation has been applied to the defect generation and property modification of *h*-BN [39]. Here, we have systematically performed simulations on *h*-BN irradiated by He, Ne, Ar, Kr, and Xe ions, and compared the results with available APMD studies [69]. The atomic structure of *h*-BN and the schematic diagram of the irradiation system are shown in Fig. 6(a) and 6(b), respectively. Different from graphene, the sublattice of bipartite structure in *h*-BN involves two different elements (B and N). Fig. 6(c) and 6(e) present the calculated average numbers of sputtered B atoms and N atoms as a function of ion energy, respectively. Obviously, the sputtering yields for both B and N atoms first increase with the incident energy until a maximum value is reached, after which the sputtering yields begin to decrease due to the reduction of cross section for defect generation, similar to the case of graphene. Moreover, the average number of sputtered N atoms is slightly larger than that of B atoms. These observations are in excellent agreement with previous APMD simulations [see Fig. 6(d) and 6(f)] [69].

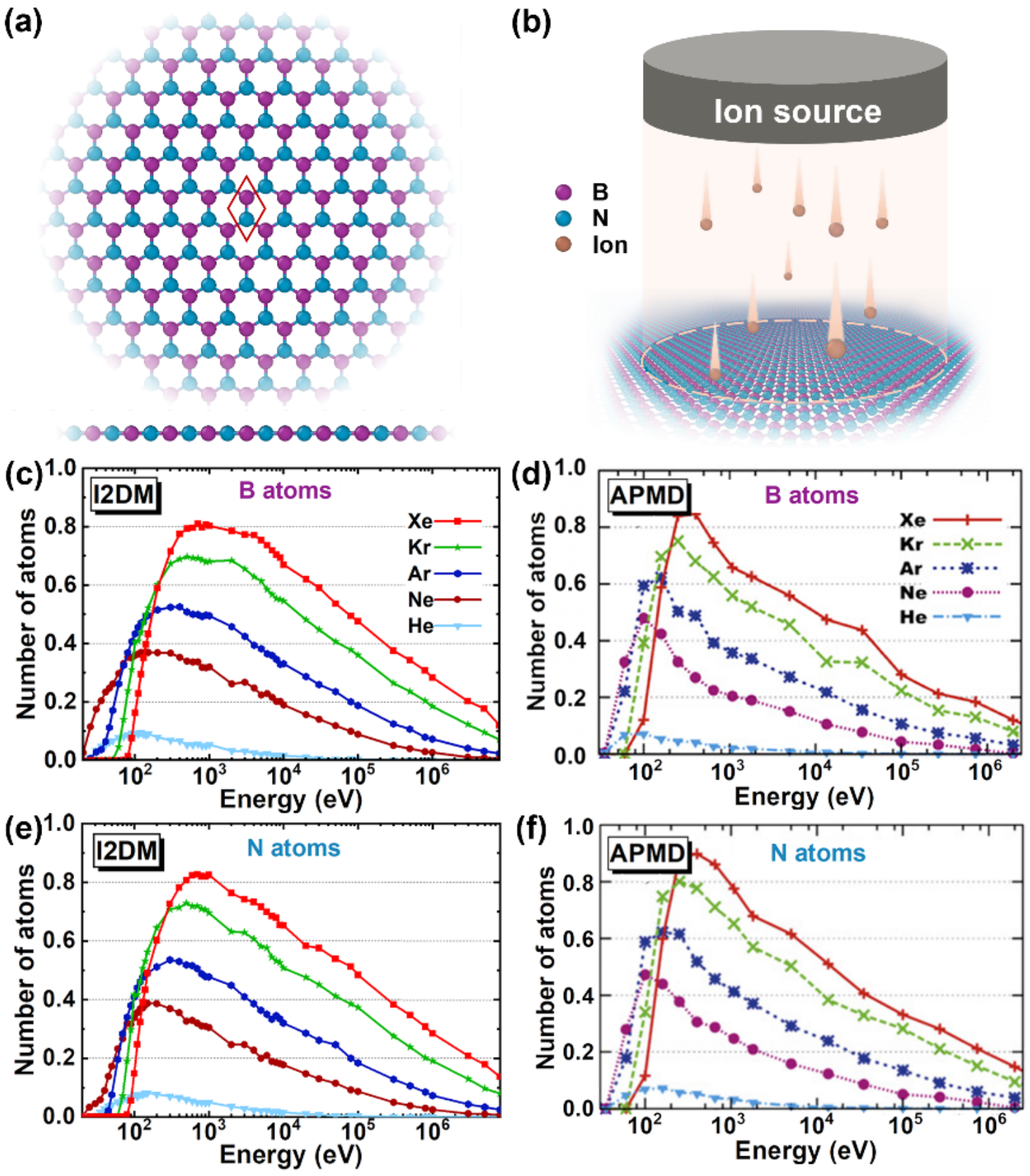

**Fig. 6** (a) Atomic structure of *h*-BN, with the unit cell indicated. (b) Schematic of the ion irradiation system. (c,d) Average number of sputtered B atoms as function of ion energy obtained by I2DM and APMD. (e,f) Average number of sputtered N atoms as function of ion energy obtained by I2DM and APMD. The APMD results are from literature [69]. Modified with permission [69]. Copyright 2011, Elsevier.

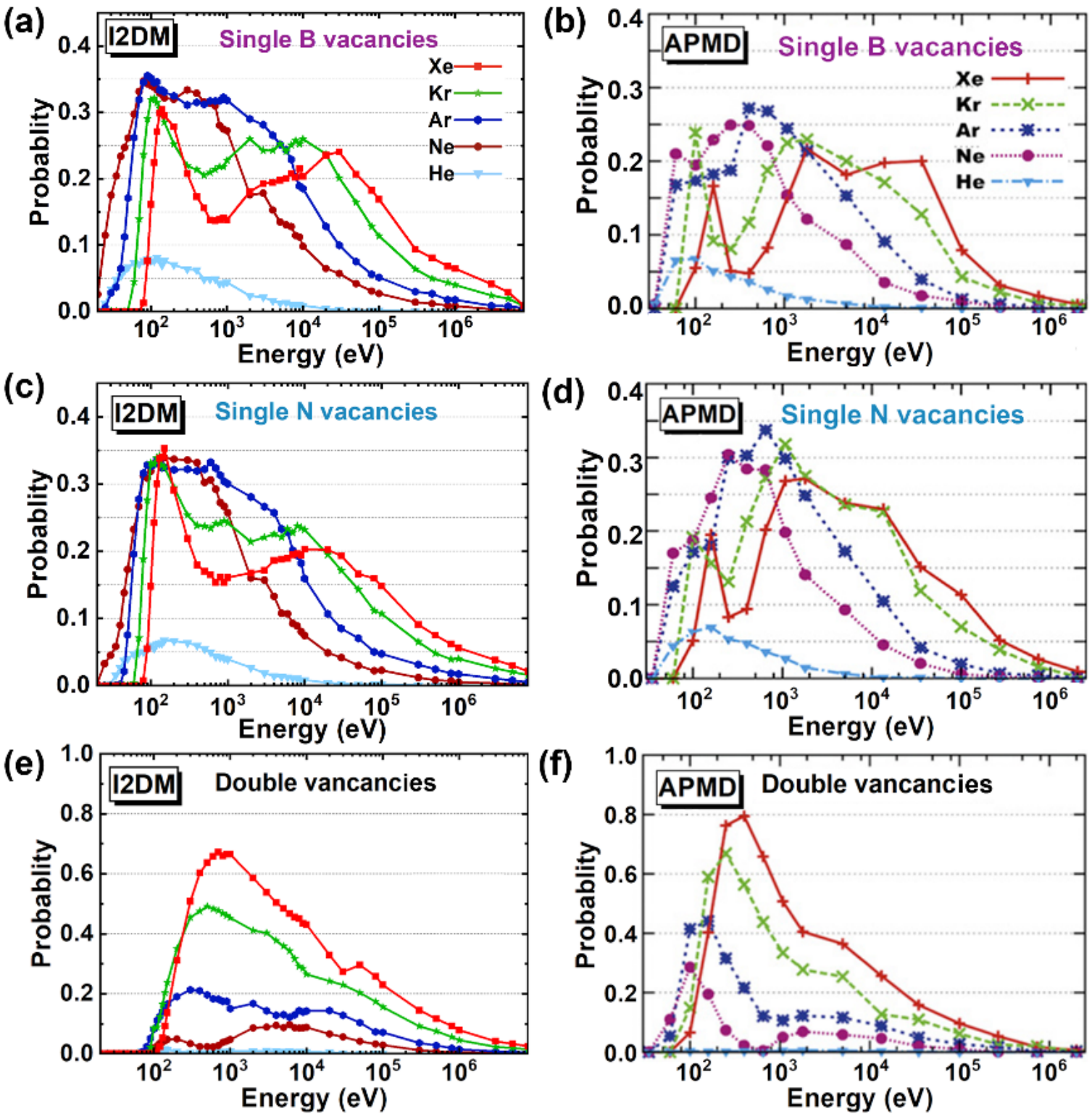

**Fig. 7** Production of vacancies in *h*-BN under the irradiation of He, Ne, Ar, Kr and Xe ions obtained by I2DM and APMD. The APMD results are from literature [69]. (a,b) Formation probability of single B vacancies as a function of incident energy. (c,d) Formation probability of single N vacancies as a function of incident energy. (e,f) Formation probability of double vacancies as a function of incident energy. Modified with permission [69]. Copyright 2011, Elsevier.

Detailed analyses of the generated defects suggest that single and double vacancies account for more than 95% of all defects. We thus focus on the probabilities of single B (N) and double vacancy formation, where are presented in Fig. 7. For He, Ne and Ar ion irradiation, the obtained formation probabilities of both single and double vacancies first increase quickly with incident energy, and then reduce gradually [Fig. 7(a), 7(c) and 7(e)]. For heavy ion species like Xe and Kr, two peaks emerge in the probabilities of both B and N single vacancies in the energy range of 300 eV ~ 10 keV, with the valley between two peaks corresponding exactly to the probability peak for the double vacancy formation. Therefore, when the initial kinetic energy of incident ion lies within this energy range, PKA can acquire enough energy to cause cascade collision, leading to displacement of an adjacent target atom and formation of a double vacancy. Importantly, our simulated results match well with the available APMD data [see Fig. 7(b), 7(d) and 7(f)] [69].

### *3.3 $MoS_2$*

2D $MoS_2$ is a direct band gap semiconductor with high carrier mobility, and ion irradiation have also been employed for its property modification [75,76]. Previously, the sputtering of atoms in 2D $MoS_2$ under Ar ion beam irradiation has been investigated by classical MD simulations in the context of high-performance nanodevices [77]. Here, we use I2DM to perform MC simulations using the same initial kinetic energy and fluence of Ar ion beam. Fig. 8(a) shows the atomic structure of $MoS_2$ and the irradiation system. The calculated variations of the total number of sputtered atoms (Mo+S) with increasing irradiation fluence are presented in Fig. 8(b). Notably, the number of sputtered atoms increases with higher irradiation fluence, following a nearly linear fashion. This is highly consistent with previous MD simulations [77]. The total number of sputtered atoms (Mo+S) and the number of sputtered S atoms as a function of incident energy are shown in Fig. 8(c) and 8(d), respectively. We can see that with increased incident energy, both numbers increase rapidly and then become saturated, which is also in accordance with the MD simulations [77].

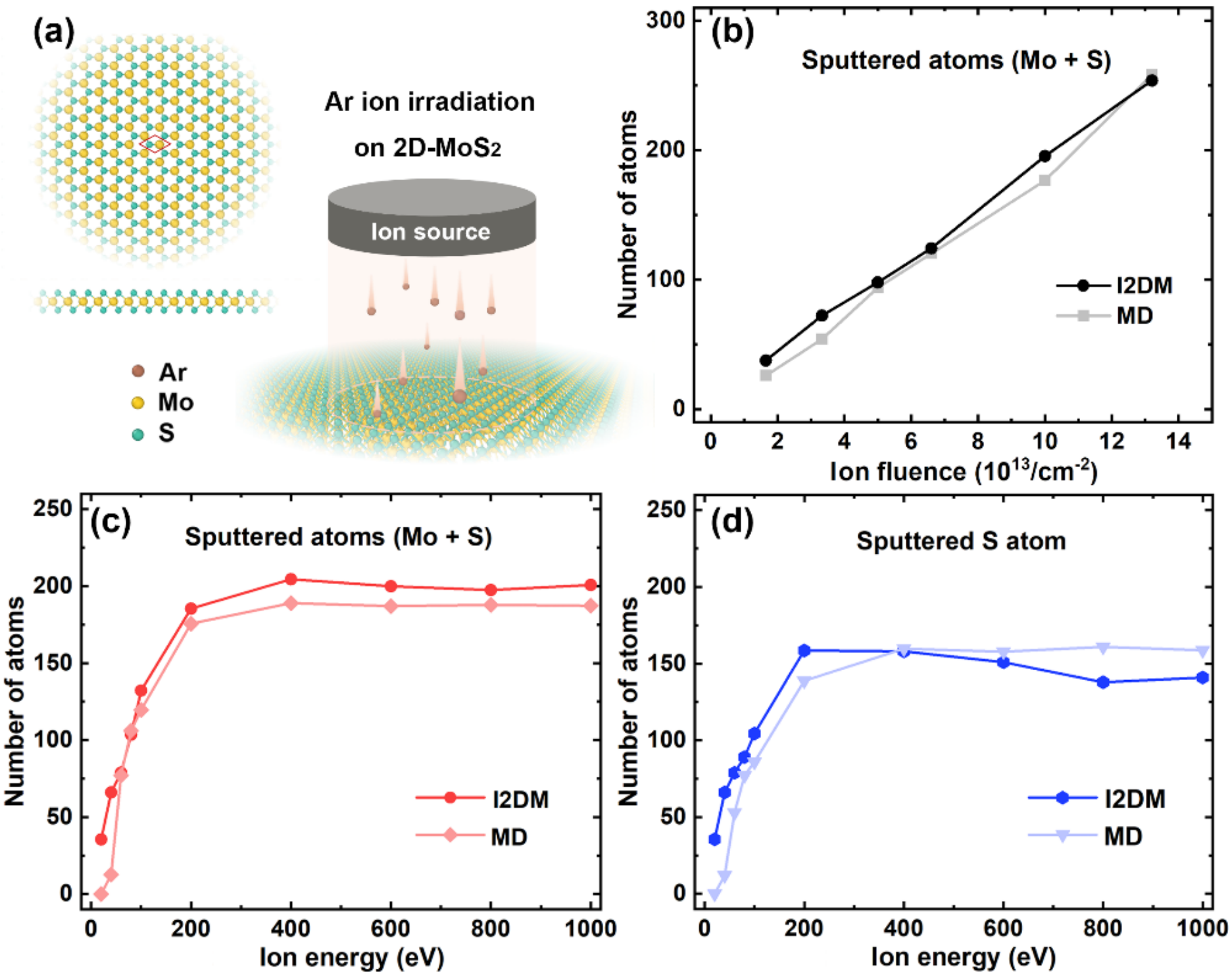

**Fig. 8** (a) Atomic structure of $MoS_2$ with the unit cell indicated, and schematic of the ion irradiation system. (b) Total number of sputtered atoms (Mo+S) as function of ion fluence obtained by I2DM and MD. (c) Total number of sputtered atoms (Mo+S) as function of ion fluence obtained by I2DM and MD. (d) Number of sputtered S atoms as function of ion fluence obtained by I2DM and MD. The MD data is obtained from literature [77].

## 4. Conclusion

In summary, we have developed a MC framework I2DM for simulating ion irradiation on 2D materials based on BCA and demonstrated its potential in graphene, *h*-BN and $MoS_2$. The simulated results on defect formation are excellent agreement with available experimental measurements and MD data. It should be noted that apart from the defect type and yield, the detailed irradiation process and the morphology of irradiated material could be also readily recorded (see supplementary Fig. S1-S3 and Videos V1-V3). The key advantages of I2DM lie in the explicit description of the atomic structure of target material and the capability to calculate large-size systems ($> 10^5$ atoms). As the incident ion species, kinetic energy, ion fluence and incident angle are controllable in I2DM, it will be particularly attractive to determine the irradiation conditions according to the target material properties based on an inverse design scheme, which deserves for future research. Meanwhile, 2D materials are usually supported on a certain substrate during synthesis or device fabrication, and it will be interesting to explore the role of substrate in influencing the irradiation response [78]. As the BCA approach is general and easily applicable to other 2D systems, with high fidelity, generality and computational efficiency, we believe I2DM could not only shed light on the microscopic mechanisms of ion irradiation response of 2D systems, but also provide a valuable approach for designing and optimizing new materials and devices for practical applications.

## Declaration of competing interest

The authors declare that they have no known competing financial interests or personal relationships that could have appeared to influence the work reported in this paper.

## Acknowledgements

This work is supported by the Fundamental Research Funds for Central Universities, the National Key R&D Program of China (Grant No. 2022YFF0708800), the Natural Science Foundation of Zhejiang

Province (Grant No. LZ22A040004), the National Natural Science Foundation of China (Grant No. 11674042), and the Research Funding of Hangzhou International Innovation Institute of Beihang University (Grant No. 2024KQ003). We also acknowledge the support from the Center for High-Performance Computing of Beihang University (BHHPC) and the High-Performance Supercomputing Center of Hangzhou International Innovation Institute, Beihang University.